\pdfoutput=1 
\documentclass{trbunofficial}
\usepackage{multirow}
\usepackage{tabularx}
\usepackage{array}
\usepackage{makecell}
\usepackage{float}
\usepackage{booktabs}
\usepackage{adjustbox}

\AtBeginDocument{\setlength{\bibhang}{0.3in}}

\begin{document}

\title{When Old Is New: Can Aging Transportation Infrastructure Provide the Perfect Implementation Spots for Regional Air Mobility?}

\TRBauthor{Donghyun Yoon}{Graduate School of Artificial Intelligence, Korea Advanced Institute of Science and Technology}{tloveu49@kaist.ac.kr}[Daejeon, Republic of Korea, 34141]
\TRBauthor{Seyun Kim}{Department of Air and Space Transportation, Korea Transport Institute}{seyun@koti.re.kr}[Sejong, Republic of Korea, 30147]
\TRBauthor*{Yoonjin Yoon}{Department of Civil and Environmental Engineering, Korea Advanced Institute of Science and Technology}{yoonjin@kaist.ac.kr}[Daejeon, Republic of Korea, 34141]

\AuthorHeaders{Yoon, Kim, and Yoon}

\maketitle

\section{Abstract}

\noindent\textbf{Objectives:}~The contraction of legacy public transit networks, particularly intercity bus systems, necessitates structural interventions to sustain regional connectivity. This study proposes a methodological framework to integrate Regional Air Mobility (RAM) into aging ground transportation infrastructure through the adaptive reuse of stranded transit facilities, operated as a public demand-responsive service rather than a premium air-taxi product.

\hfill\break%
\noindent\textbf{Methods:}~Utilizing complex network theory and General Transit Feed Specification (GTFS) data, a multi-stage topology optimization process is developed. The framework employs consensus clustering based on the Leiden algorithm and centrality profiling (PageRank and HITS) to objectively identify structural vulnerabilities and designate legacy terminals as regional RAM hubs. A demand-responsive transit (DRT) RAM overlay is generated to bridge identified peripheral nodes with the central network. The framework is demonstrated on the South Korean intercity bus network across 110 experimental scenarios.

\hfill\break%
\noindent\textbf{Findings:}~Under the selected configuration ($\alpha=0.8$, PageRank, 30\% inclusion), 404 aerial links reduce the effective network diameter from 3 to 2 and average travel time by 46\%, a topological upper bound that remains at 43\% after screening out metropolitan-rail satellite nodes. Across the 110-scenario space, reductions reach up to 54\%. Furthermore, the augmented multimodal network exhibits enhanced structural robustness against targeted node disruptions, delaying fragmentation under the sequential removal of critical hubs.

\hfill\break%
\noindent\textbf{Novelty:}~This work reframes decommissioned transit terminals as strategically located stranded assets and provides a transferable, data-driven topology optimization procedure for converting them into vertiports that anchor a public demand-responsive RAM overlay.

\hfill\break%
\noindent\textbf{Practical Applications:}~The findings support the feasibility of retrofitting existing transport nodes as vertiports, providing regional planners with a decision-support tool for deploying scalable and resilient aerial mobility systems while circumventing the prohibitive capital costs of greenfield vertiport development.

\hfill\break%
\noindent\textit{Keywords}: Regional Air Mobility; Aging Transportation; Stranded Assets; Complex Network Theory; Multimodal Integration; Infrastructure Retrofitting; Demand-Responsive Transit (DRT)
\newpage

\section{Introduction}\label{sec:intro}

Legacy intercity bus networks, which historically served as the backbone of regional mobility, are contracting across the globe, and the ground infrastructure they leave behind is being abandoned. Throughout, ``aging'' denotes this demand-driven decline and decommissioning rather than physical deterioration alone. Driven by profitability constraints, the US intercity bus industry has systematically decommissioned downtown depots, relocating services to curbside operations and degrading multimodal connectivity \citep{schwieterman2024back}. Similarly, operator withdrawal in Western Canada has fragmented regional transit and disproportionately isolated rural communities \citep{perrymissing}. South Korea exemplifies this trajectory in an accelerated form. The intercity and express bus network that long provided the primary mechanism for connecting cities \citep{pucher2005public} has been superseded by the expansion of high-speed rail networks and increased private vehicle ownership \citep{MoITTransportSector}. Between 2019 and 2021, the national modal share of buses decreased from 23.0\% to 12.3\% \citep{MoITTransportSector}. Bus operators responded to the reduced demand by rationalizing routes and frequencies. In Gyeonggi Province, intercity bus routes decreased by approximately 45\% between 2018 and 2023 \citep{gyeonggi}, and the number of operational bus terminals nationwide declined from 326 in 2018 to 295 in 2024 \citep{terminaldec2024}. The closure of these terminals reduces public transport accessibility, potentially accelerating regional population decline by severing the connectivity of rural communities to the national economy \citep{lucas2012transport}.

Traditional ground-based solutions to restore this lost connectivity are economically unviable. Subsidizing failing bus routes in low-density areas leads to severe financial deficits, and undertaking capital-intensive high-speed rail extensions is unjustifiable without massive passenger demand \citep{albalate2012high}. The decommissioning of legacy ground transit hubs, however, generates a portfolio of strategically located stranded assets that can be adaptively reused for next-generation transportation systems, specifically Regional Air Mobility (RAM). Utilizing electric or hybrid-electric propulsion technologies, RAM is structurally optimized to serve the 100 to 300 km regional operational envelope. This range represents a critical mobility gap, as ground-based public transit suffers from severe time inefficiencies and conventional commercial aviation lacks economic viability \citep{rolandberger2022ram}. The proposed integration does not presuppose shifting budget-conscious bus riders onto premium air taxis. Rather, the aging terminals themselves are the asset. Their large spatial footprints, central locations, and established utility and grid connections make them ideal candidates for vertiport conversion, and retrofitting these legacy terminals circumvents the prohibitive capital costs of greenfield vertiport development while restoring regional connectivity \citep{brink2023short}. Short, road-competitive gaps remain the province of ground-based demand-responsive services, while the RAM overlay targets the longer regional linkages that terminal closures sever from the national network.

\begin{figure}[!htbp]
    \centering
    \includegraphics[width=\textwidth]{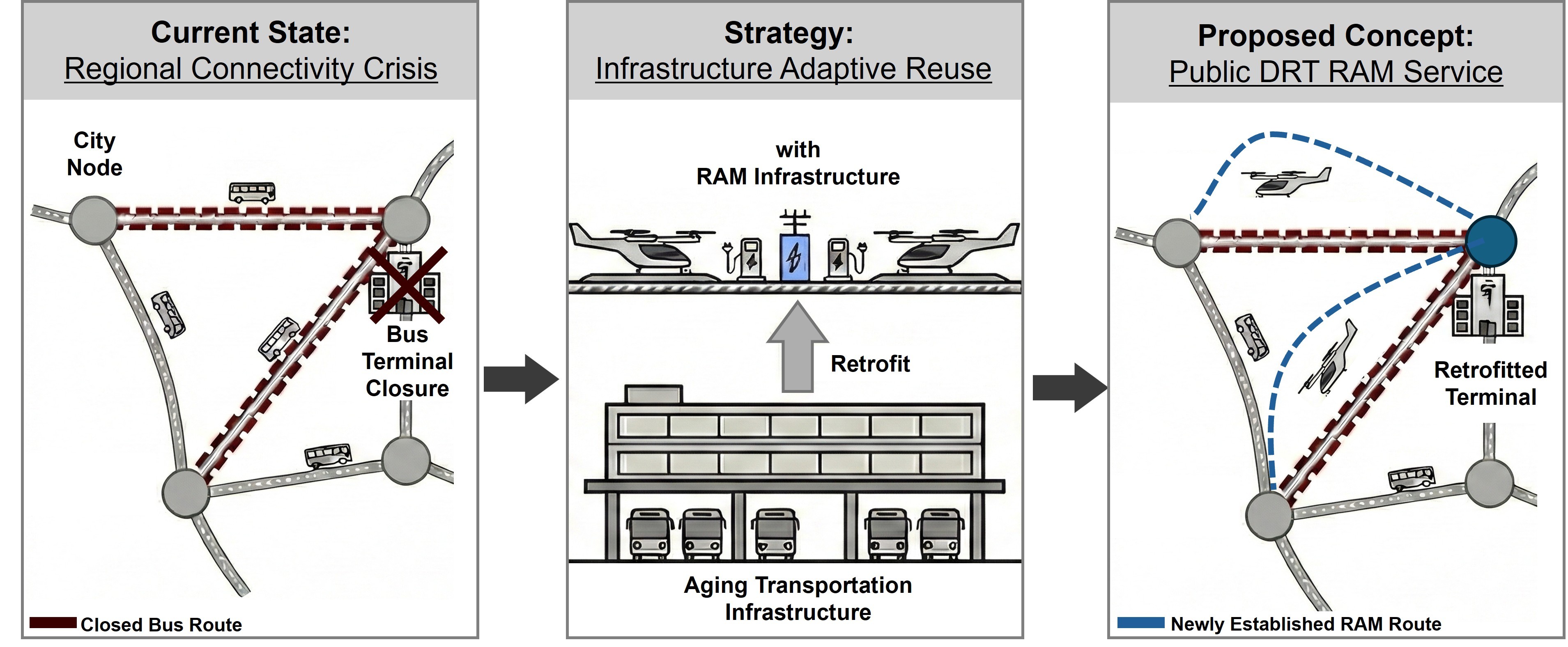}
    \caption{Operational concept for RAM integration: adaptive reuse of legacy infrastructure to enable public DRT RAM services.}
    \label{fig:concept}
\end{figure}

Our study applies complex network theory to identify nodes critical for network stability and efficiency \citep{derrible2011applications, kwon2012intercity}, and proposes a generalizable framework to integrate RAM into existing transport networks, validated through a case study of the South Korean intercity bus system. Figure \ref{fig:concept} illustrates the practical application of this framework, which leverages the adaptive reuse of these legacy infrastructures to establish a public Demand-Responsive Transit (DRT) RAM service in direct response to the connectivity crisis caused by terminal closures. Unlike traditional fixed-route bus services, a DRT RAM model dynamically routes aircraft based on real-time passenger requests, thereby improving fleet utilization and supporting economic sustainability \citep{sun2021operational}. This positions RAM as a scalable and equitable public mobility solution rather than an exclusive luxury service.

This paper makes the following contributions.
\begin{enumerate}
    \item A transferable topology optimization framework that reframes decommissioned bus terminals as stranded assets and couples consensus-based community detection with centrality profiling to designate vertiport sites and generate a public demand-responsive RAM overlay.
    \item An empirical application to the South Korean intercity bus network across 110 scenarios, in which the selected configuration reduces the effective diameter from 3 to 2 and average travel time by 46\% (43\% after demand-side screening), with improved robustness under targeted attacks.
    \item A deployment-oriented assessment that bounds these gains through operational-envelope, block-speed, waiting-time, and screening sensitivities, and connects the framework to existing regulatory and subsidy instruments.
\end{enumerate}

The remainder of this paper is organized as follows. The LITERATURE REVIEW section reviews RAM infrastructure constraints, analytical approaches to transportation systems, and multimodal retrofitting, and identifies the research gap. The METHODOLOGICAL FRAMEWORK section details the four-phase topology optimization process, which the CASE STUDY section applies to the South Korean intercity bus network. The DISCUSSION section examines trade-offs, retrofitting feasibility, and policy constraints, and the CONCLUSION section summarizes the findings and limitations.

\section{Literature Review}

\subsection{Regional Air Mobility and Infrastructure Constraints}
Regional Air Mobility (RAM), a strategic subset of Advanced Air Mobility (AAM), utilizes emerging aviation technologies to serve underutilized airports for medium-distance travel \citep{rolandberger2022ram}. Unlike urban-centric AAM, RAM focuses on interregional connectivity. \citet{antcliff2021regional} established the foundational definition of RAM, identifying it as a transformative system that leverages advanced propulsion, autonomy, and digital infrastructure to yield significant societal and economic benefits. \citet{brink2023short} further validated its competitive advantage over conventional ground transport.

The transition from conceptual RAM models to operational implementation is hindered by vehicle-level limitations and the corresponding inadequacy of physical infrastructure. \citet{roy2021future} identified that while electric propulsion and automation are prerequisites for cost reduction on low-demand routes, current airframe viability is restricted by battery energy density and payload limitations, making operational feasibility dependent on ground facilities capable of supporting frequent charging and rapid turnaround cycles. In parallel, \citet{cox2023impacts} demonstrated that regional aviation electrification elevates peak power demand at airports, requiring capital investment in on-site generation and battery storage.

\subsection{Analytical Approaches to Transportation Systems}
To integrate new modes like RAM into existing systems, researchers employ three primary methodologies: graph-based, GIS-based, and simulation-based analyses, whose representative applications across transportation domains are summarized in Table \ref{tab:summary}.

Graph-based analysis provides a foundational framework for examining transportation networks by representing them as interconnected nodes and links, allowing systematic evaluation of structural properties, connectivity patterns, and robustness across air, rail, road, and multimodal systems, including recent assessments of multimodal resilience with integrated urban air mobility layers \citep{ma2025assessing}. Within this graph-theoretical framework, specific link-analysis and community detection algorithms are employed for hub identification and network partitioning. The operating principles of the algorithms adopted in this study are detailed in the \customref{Methodological Framework}{sec:methodology}. While graph theory addresses topological structure, GIS-based spatial analysis integrates geographical data to assess accessibility, vulnerability, and infrastructure suitability. In the context of aviation and RAM, GIS is indispensable for facility siting, supporting weighted route planning, vertiport placement, and catchment-area mapping. Finally, simulation-based analysis offers a dynamic perspective, allowing researchers to model uncertainty, operational strategies, and travel behavior, from agent-based design of large-scale public transport networks to disruption recovery in rail systems.

\renewcommand{\arraystretch}{1.05}
\begin{table}[!htbp]
    \caption{Summary of Approaches to Transportation System Analysis and Design}\label{tab:summary}
    \small
    \begin{tabularx}{\textwidth}{llX}
    \Xhline{2.5\arrayrulewidth}
    \multicolumn{1}{c}{\textbf{Methodology}} & \multicolumn{1}{c}{\textbf{Domain}} & \multicolumn{1}{c}{\textbf{Use Case}} \\
    \Xhline{2.5\arrayrulewidth}
    \multirow[c]{4}{*}{Graph-Based}
         & Air          & Evaluated air network robustness and critical nodes \citep{kim2019node}. \\ \cline{2-3}
         & Rail         & Analyzed spatiotemporal robustness of high-speed rail \citep{jiao2020spatiotemporal}. \\ \cline{2-3}
         & Road         & Analyzed bus transit connectivity and critical elements \citep{derrible2011applications, kwon2012intercity}. \\ \cline{2-3}
         & Multi-modal  & Assessed freight and multimodal robustness via node criticality \citep{he2021robustness}. \\ \hline
    \multirow[c]{4}{*}{GIS-Based}
         & Air          & Applied weighted GIS to UAM routing and vertiport planning \citep{lee2023proposal, yoon2025highway}. \\ \cline{2-3}
         & Rail         & Assessed rail accessibility and optimized station placement \citep{ozceylan2021analysis}. \\ \cline{2-3}
         & Road         & Analyzed road accessibility and vulnerabilities with remote sensing \citep{sahitya2020evaluation, loli2022bridge}. \\ \cline{2-3}
         & Multi-modal  & Integrated multimodal networks via coverage and facility placement \citep{cavallaro2023flexible}. \\ \hline
    \multirow[c]{4}{*}{Simulation}
         & Air          & Simulated air network performance with agent-based models \citep{rothfeld2018agent}. \\ \cline{2-3}
         & Rail         & Applied simulation-optimization to train scheduling and capacity \citep{hassannayebi2021simulation, aripov2023simulation}. \\ \cline{2-3}
         & Road         & Combined road network generation with active-transport simulation \citep{jafari2022building}. \\ \cline{2-3}
         & Multi-modal  & Designed public transport networks with agent-based demand modeling \citep{manser2020designing}. \\
    \Xhline{2.5\arrayrulewidth}
    \end{tabularx}
\end{table}
\renewcommand{\arraystretch}{1}

\subsection{Sustainable Infrastructure Reuse through Multimodal Retrofitting}
Achieving sustainability in transportation infrastructure requires a strategic shift from isolated, single-modal facilities to integrated, multi-modal hubs \citep{banister2008sustainable}. This transition is effectively realized through retrofitting rather than extensive greenfield construction. The stranded-asset concept, developed in energy and climate finance to describe prematurely devalued capital \citep{caldecott2017introduction}, has yet to be operationalized for transportation infrastructure. This study extends the concept to decommissioned transit terminals.

From a physical perspective, retrofitting leverages established assets to minimize environmental impact and capital expenditure. \citet{wang2023review} exemplified this by integrating Urban Air Mobility (UAM) with conventional air transportation, reusing suburban transit infrastructure without requiring new facility footprints.

From a user experience and economic perspective, multimodal integration generates significant value through seamless connectivity. \citet{ingvardson2018effects} demonstrated that bus--rail synergies improve travel time and stimulate broader urban development, and coupling air and bus services can further expand the catchment areas of aviation facilities. Yet across these strands, vertiport siting studies remain predominantly demand-driven, and link-addition topology optimization has not been coupled with community-aware vulnerability identification for aerial-mode integration, and addressing this gap is the purpose of the framework presented next.

\section{Methodological Framework}\label{sec:methodology}

This study proposes a systematic framework to revitalize aging transportation networks by integrating RAM. The methodology follows a sequential process: modeling the existing network using GTFS data, identifying structural vulnerabilities via graph theory, designing supplementary RAM routes, and evaluating system-wide performance improvements. The overall workflow is illustrated in Figure \ref{fig:overview}, and the nomenclature is presented in Table \ref{tab:nomenclature}. Each subsection below is mirrored by a corresponding subsection of the case study.

{\setlength{\intextsep}{4pt}%
\begin{figure}[H]
    \centering
    \includegraphics[width=0.87\textwidth]{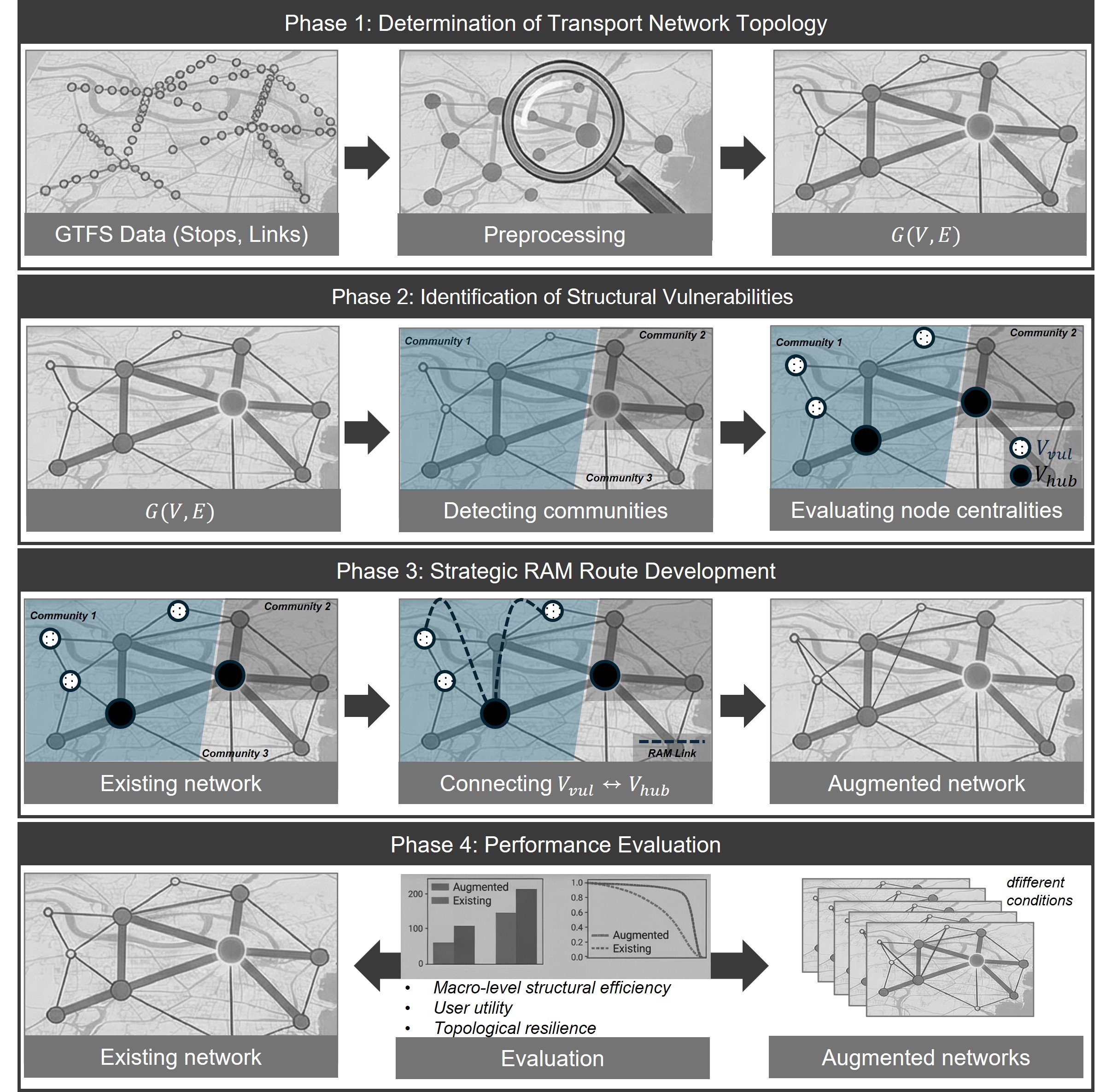}
    \caption{Overview of the proposed methodology.}
    \label{fig:overview}
\end{figure}}

\begin{table}[!t]
\centering
\renewcommand{\arraystretch}{1.0}
\caption{Nomenclature}
\small
\begin{tabular}{>{\raggedright\arraybackslash}m{0.2\textwidth}
                >{\raggedright\arraybackslash}m{0.75\textwidth}}
    \Xhline{2.5\arrayrulewidth}
\multicolumn{1}{c}{\textbf{Symbol}} & \multicolumn{1}{c}{\textbf{Description}} \\
    \Xhline{1.5\arrayrulewidth}
    \multicolumn{2}{l}{\textit{\textbf{Sets and Graphs}}} \\
    $G(V, E)$ & Directed graph where $V$ is the set of nodes and $E$ is the set of links \\
    $N$ & Total number of nodes in the network ($|V|$) \\
    $V_{hub}$ & Set of identified Regional Hub nodes \\
    $V_{vul}$ & Set of identified Vulnerable Nodes \\
    \multicolumn{2}{l}{\textit{\textbf{Parameters and Variables}}} \\
    $W_{ij}$ & Weight of the link from node $i$ to node $j$ \\
    $X_{\text{norm}}^{\text{(freq)}}$ & Normalized trip frequency of a link \\
    $X_{\text{norm}}^{\text{(dist)}}$ & Normalized Euclidean distance of a link \\
    $\alpha$ & Weighting parameter balancing frequency and distance ($0 \leq \alpha \leq 1$) \\
    $d$ & Damping factor of the PageRank algorithm \\
    \multicolumn{2}{l}{\textit{\textbf{Metrics}}} \\
    $Q$ & Modularity of a network partition \\
    $ARI$ & Adjusted Rand Index between two partitions \\
    $PR(v)$ & PageRank score of node $v$ \\
    $a(v)$, $h(v)$ & Authority and hub scores of node $v$ (HITS) \\
    $D_{eff}$ & Effective Diameter (90th percentile of shortest path lengths) \\
    $C_D(v)$, $C_B(v)$, $C_C(v)$ & Total Degree, Betweenness, and Closeness Centrality of node $v$ \\
    $T_{avg}$ & Average travel time across all node pairs \\
    $R$      & Structural Robustness index of the network \\
    \Xhline{2.5\arrayrulewidth}
\end{tabular}
\label{tab:nomenclature}
\end{table}
\renewcommand{\arraystretch}{1}

\subsection{Network Topology Construction}
This phase establishes the foundational mathematical representation of the existing public transit network using General Transit Feed Specification (GTFS) data. The system is modeled as a directed graph $G(V, E)$, where $V$ is the set of nodes and $E$ is the set of links. To ensure topological accuracy, raw GTFS data is preprocessed by spatially aggregating stops within the same administrative region into single nodes and eliminating duplicate coordinates. Each node in $G$ represents a transit station or terminal functioning as an intermediate transfer point within the network, rather than a true trip origin or destination. The model therefore captures the structural connectivity of the transfer infrastructure itself, not origin--destination passenger demand.

With the topology $G(V, E)$ defined, link weights are assigned to quantify connection efficiency. We postulate that efficiency is governed by two primary operational factors: it is positively correlated with service frequency, which reduces wait times \citep{vuchic2017urban}, and negatively correlated with travel distance, which increases spatial impedance \citep{latora2001efficient}. To ensure consistency across different scales, both frequency ($X^{\text{(freq)}}$) and Euclidean distance ($X^{\text{(dist)}}$) are normalized using min-max scaling:

\begin{equation}
    X_{\text{norm}} = \frac{X - \min(X)}{\max(X) - \min(X)}
\label{eq:normalization}
\end{equation}

The weight $W_{ij}$ for a link connecting node $i$ and $j$ is formulated as a convex combination of the normalized trip frequency ($X_{\text{norm}}^{\text{(freq)}}$) and the complement of the normalized distance ($X_{\text{norm}}^{\text{(dist)}}$), so that shorter links receive higher weights while all terms remain bounded in $[0,1]$:

\begin{equation}
    W_{ij} = \alpha \cdot X_{\text{norm}}^{\text{(freq)}} + (1 - \alpha) \cdot \left( 1 - X_{\text{norm}}^{\text{(dist)}} \right)
\label{eq:fusion}
\end{equation}

The parameter $\alpha$ ($0 \leq \alpha \leq 1$) serves as a tuning factor to analyze the trade-off between operational frequency and spatial proximity. A higher $\alpha$ emphasizes service frequency, while a lower $\alpha$ prioritizes geographical closeness.

\subsection{Structural Vulnerability Identification}
This phase identifies structurally vulnerable nodes within the established network topology by detecting communities and evaluating node centralities. The objective is to pinpoint peripheral areas lacking robust connectivity to regional transfer hubs.

\subsubsection{Community Detection via Consensus Clustering}
The graph is first partitioned into disjoint communities using the Leiden algorithm. Community detection algorithms of this family seek the partition that maximizes modularity ($Q$), which measures how much more densely nodes within a community are connected than would be expected in a randomized network with the same degree distribution:

\begin{equation}
    Q = \frac{1}{2m} \sum_{i,j} \left[ W_{ij} - \frac{k_i k_j}{2m} \right] \delta(c_i, c_j)
\label{eq:modularity}
\end{equation}
where $W_{ij}$ is the link weight, $k_i = \sum_j W_{ij}$ is the weighted degree of node $i$, $m$ is the total link weight in the network, $c_i$ is the community of node $i$, and $\delta(c_i, c_j) = 1$ if $c_i = c_j$ and 0 otherwise. Unlike the traditional Louvain method \citep{blondel2008fast}, the Leiden algorithm guarantees connected communities and optimizes modularity through successive local moving, refinement, and aggregation phases \citep{traag2019louvain}. For community detection, the directed network is treated as undirected, symmetrizing service flows between node pairs. Because $W_{ij}$ is a composite quantity, modularity on $W$ measures service-weighted cohesion, and the sweep endpoints $\alpha=0$ and $\alpha=1$ recover pure distance-only and frequency-only partitions.

Because modularity optimization is heuristic, independent executions may return different partitions. To mitigate this stochastic nature, a consensus clustering approach is employed \citep{lancichinetti2012consensus}. The network is partitioned across $K$ independent iterations, and the pairwise similarity of the resulting partitions is quantified using the Adjusted Rand Index (ARI) \citep{hubert1985comparing}:

\begin{equation}
    ARI = \frac{\sum_{i} \sum_{j} \binom{N_{ij}}{2} - E}
    {\frac{1}{2} \left[ \sum_{i} \binom{N_{i\cdot}}{2} + \sum_{j} \binom{N_{\cdot j}}{2} \right] - E},
    \qquad
    E = \frac{\sum_{i} \binom{N_{i\cdot}}{2} \sum_{j} \binom{N_{\cdot j}}{2}}{\binom{N}{2}}
\label{eq:ari}
\end{equation}
where $N_{ij}$ denotes the number of nodes in common between community $i$ of one partition and community $j$ of another; $N_{i\cdot}$ and $N_{\cdot j}$ represent the total number of nodes in the respective communities. An ARI-based consensus matrix is constructed over all iteration pairs, and the partition exhibiting the highest average similarity to all others is selected as the representative community structure.

\subsubsection{Hub Identification via Centrality Profiling}
Within each detected community, critical regional hubs ($V_{hub}$) are identified using two complementary link-analysis algorithms, PageRank and HITS (Hyperlink-Induced Topic Search). Both were originally developed for ranking web pages and are adapted here to directed, weighted passenger flow networks. Because they are less familiar outside the computing community, their operating principles are outlined below.

PageRank models a random traveler who repeatedly follows outgoing service links, occasionally restarting at a random node. The importance of a node is the stationary probability that the traveler is found there, computed recursively from the structure of incoming links \citep{brin1998anatomy}:

\begin{equation}
    PR(v_i) = \frac{1-d}{N} + d \sum_{v_j \in B(v_i)} \frac{W_{ji}}{\sum_{v_k \in Out(v_j)} W_{jk}} \, PR(v_j)
\label{eq:pagerank}
\end{equation}
where $B(v_i)$ is the set of nodes with links pointing to $v_i$, $Out(v_j)$ is the set of nodes that $v_j$ points to, and $d$ is the damping factor (set to the conventional 0.85). In a transit context, a high PageRank score indicates a terminal that is continuously reachable through well-served corridors, signaling high passenger flow potential.

The HITS algorithm assigns each node two mutually reinforcing scores: an authority score $a(v)$, high for major destinations pointed to by many important origins, and a hub score $h(v)$, high for origins that channel travelers toward major destinations \citep{kleinberg1998authoritative}:

\begin{equation}
    a(v) = \sum_{u:\,(u,v) \in E} W_{uv}\, h(u), \qquad h(v) = \sum_{u:\,(v,u) \in E} W_{vu}\, a(u)
\label{eq:hits}
\end{equation}
with both score vectors normalized and iterated until convergence. Like PageRank, the algorithm operates on the weighted directed network. In a transit network, authorities correspond to dominant destination terminals, while hubs correspond to feeder terminals that concentrate and distribute regional flows. This directional distinction captures transfer structure that undirected centrality measures cannot.

Nodes ranking highest in these metrics within their respective communities are designated as regional hubs ($V_{hub}$). Nodes exhibiting low centrality scores (e.g., the bottom 10--50\%) are classified as vulnerable nodes ($V_{vul}$), serving as the primary targets for subsequent RAM intervention. Low centrality is a supply-side indicator of network peripherality rather than of unmet demand. In application, candidate vulnerable nodes should additionally be screened against population and alternative-mode availability before being designated as underserved.

\subsection{RAM Route Development}
This phase formulates a targeted routing strategy to bridge the identified structural gaps by connecting vulnerable nodes directly to regional hubs, shifting from fixed-schedule operations to demand-responsive transit (DRT). Direct links are established between $V_{hub}$ and $V_{vul}$. To systematically determine the scale of RAM intervention, a configurable inclusion ratio based on centrality percentiles is applied. Designating a specific proportion of the lowest-ranking nodes as $V_{vul}$ allows for dynamic scaling of the network overlay.

\subsection{Performance Evaluation}
This final phase systematically evaluates the augmented network's performance across three dimensions: macro-level structural efficiency, user utility, and topological resilience.

Macro-level structural efficiency evaluates the overarching connectivity and physical layout of the network, assessed using the number of links and the effective diameter ($D_{eff}$), defined as the 90th percentile of the shortest path lengths, offering a robust metric insensitive to outliers compared to the standard network diameter. $D_{eff}$ follows the interpolated convention truncated to an integer. All topological metrics are computed on the unweighted hop structure. Link lengths at the evaluation stage are measured as haversine great-circle distances between city centroids, which refine the planar Euclidean distances used during network construction.

User utility quantifies the temporal benefits experienced by passengers within the augmented network, measured through the average travel time ($T_{avg}$), which aggregates temporal costs across all node pairs:

\begin{equation}
    T_{avg} = \frac{1}{N(N-1)} \sum_{u, v \in V, u \neq v} t(u, v)
\end{equation}
where $N$ is the total number of nodes and $t(u, v)$ denotes the minimum travel time between node $u$ and $v$.

Topological resilience measures the network's capacity to maintain operational integrity under targeted disruptions. To evaluate this robustness, three targeted attack sequences are simulated, in which nodes are sequentially removed in descending order of total degree ($C_D$), betweenness ($C_B$), and closeness ($C_C$) centrality, respectively, and the resulting robustness values are averaged across the three sequences:

\begin{equation}
    C_D(v) = d_{in}(v) + d_{out}(v), \qquad C_B(v) = \sum_{s \neq v \neq t} \frac{\sigma_{st}(v)}{\sigma_{st}}, \qquad C_C(v) = \frac{1}{\sum_{u \neq v} d(v, u)}
\end{equation}
where $d_{in}(v)$ and $d_{out}(v)$ denote the in-degree and out-degree of node $v$ in a directed graph, $d(v, u)$ denotes the geodesic distance, and $\sigma_{st}$ denotes the total number of shortest paths from node $s$ to $t$.

The degradation profile under attack is quantified by evaluating the network's structural robustness ($R$). Following established methodologies \citep{schneider2011mitigation}, this metric measures the integral of the largest connected component (LCC) size throughout the sequential node removal process:

\begin{equation}
    R = \frac{1}{N} \sum_{i=1}^{N} \frac{S(i)}{N}
\end{equation}
where $S(i)$ represents the size of the LCC after the $i$-th node is removed. The value of $R$ ranges between $1/N$ and $0.5$, with higher values indicating architectures that maintain global connectivity under the failure of critical hubs \citep{schneider2011mitigation}.

This evaluation framework imposes no definitive formula or universal weighting scheme. The prioritization of structural efficiency, user utility, and infrastructure constraints is context-dependent, leaving planners a flexible decision-support tool.

\section{Case Study: South Korea}\label{sec:casestudy}

A case study was conducted using the South Korean intercity bus network based on the established framework. The following subsections mirror the four phases of the methodological framework, from network topology construction and structural vulnerability identification to RAM route development and performance evaluation, and conclude with the specification of the optimal integrated network.

\subsection{Network Topology Construction}
\begin{figure}[htbp]
    \centering
    \includegraphics[width=\textwidth]{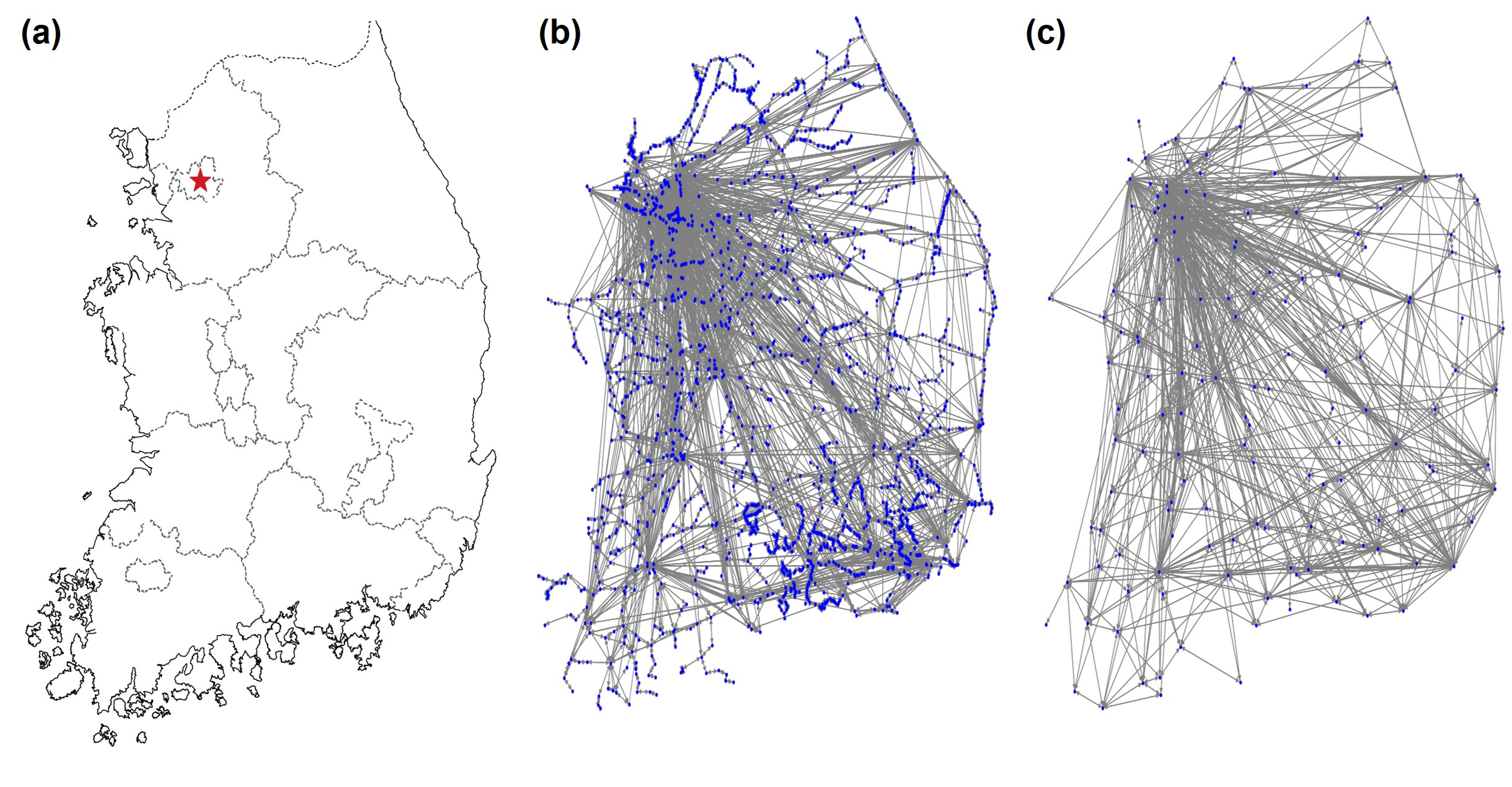}
    \caption{The process of network construction: (a) spatial distribution of bus stops within the study area, (b) initial stop-level directed network, and (c) final aggregated city-level network constructed via the proposed weighting function.}
    \label{fig:network_construction}
\end{figure}

The topological framework of the intercity bus network was constructed using the GTFS dataset provided by the Korea Transport Institute (KOTI), representing a snapshot of standard weekday operations in March 2022. The key elements extracted from the dataset for network construction are detailed in Table \ref{tab:gtfs}. The network scope focuses on the intercity and express bus systems covering the inland regions of South Korea, as illustrated in the spatial distribution of stops in Figure \ref{fig:network_construction}a.

\begin{table}[!htbp]
    \caption{GTFS Data Fields Used for Network Construction}\label{tab:gtfs}
    \small
    \renewcommand{\arraystretch}{1.15}
    \setlength{\tabcolsep}{4pt}
    \begin{tabularx}{\textwidth}{l>{\hsize=1.55\hsize}X>{\hsize=0.45\hsize}X}
    \Xhline{2.5\arrayrulewidth}
    \textbf{Data} & \multicolumn{1}{c}{\textbf{Fields}} & \multicolumn{1}{c}{\textbf{Description}} \\
    \Xhline{2.5\arrayrulewidth}
    Stops      & stop\_id, stop\_name, stop\_lat, stop\_lon & Stop ID, location \\ \hline
    Agency     & agency\_id, agency\_name, agency\_url, agency\_timezone & Operator metadata \\ \hline
    Routes     & route\_id, agency\_id, route\_short\_name, route\_long\_name, route\_type & Route ID and type \\ \hline
    Trips      & route\_id, service\_id, trip\_id & Trip--service link \\ \hline
    Stop Times & trip\_id, arrival\_time, departure\_time, stop\_id, stop\_sequence & Times, stop order \\ \hline
    Calendar   & service\_id, monday--sunday, start\_date, end\_date & Service validity \\
    \Xhline{2.5\arrayrulewidth}
    \end{tabularx}
    \setlength{\tabcolsep}{6pt}
    \renewcommand{\arraystretch}{1}
\end{table}

The network modeling process follows a hierarchical approach. Initially, the system is represented as a directed graph where nodes correspond to individual bus stops and links represent scheduled service routes, resulting in the stop-level topology shown in Figure \ref{fig:network_construction}b. To facilitate a macroscopic analysis of regional connectivity, this fine-grained graph was spatially aggregated into administrative districts as shown in Figure \ref{fig:network_construction}c. In this aggregated network, parallel edges between identical city pairs were consolidated and redundant counts eliminated by mapping consecutive stops to their respective administrative regions. Consistent with the framework definition, the resulting city-level nodes function as intermediate transfer points in the graph rather than as true trip origins or destinations. Once the topology was established, link weights were assigned following the efficiency weighting function (Equation \ref{eq:fusion}), populating the model with the normalized trip frequency derived from the GTFS schedule and the normalized Euclidean distance between city centroids. The parameter $\alpha$ was varied from 0 to 1 in increments of 0.1, yielding 11 distinct network scenarios that shift the network definition from a distance-dominant structure (emphasizing geographical proximity) to a frequency-dominant structure (emphasizing current operational demand). All input data follow the open GTFS standard, and the analysis pipeline is available from the authors upon request, supporting full reproducibility of the reported results.

\subsection{Structural Vulnerability Identification}
To identify robust transport communities, the consensus clustering approach was applied by performing 1,000 Leiden iterations for each of the 11 network scenarios and selecting the most consistent partition for each $\alpha$ via the ARI-based consensus matrix (Equation \ref{eq:ari}). The resulting community structures are summarized in Table \ref{tab:community_detection}. Lower $\alpha$ values ($0 \leq \alpha \leq 0.5$), which prioritize spatial proximity, consistently yielded six communities, with $\alpha=0.4$ differing only in the reassignment of two nodes (Group 2). This consistency suggests a strong, geographically anchored regionality in the current bus network. Conversely, higher $\alpha$ values, which emphasize service frequency, resulted in slightly merged or reconfigured communities (Groups 3--7).

\begin{table}[!htbp]
    \caption{Results of Community Detection}\label{tab:community_detection}
    \centering
    \small
    \renewcommand{\arraystretch}{1.05}
    \begin{tabular*}{\textwidth}{@{\extracolsep{\fill}}llccccccc}
    \Xhline{2.5\arrayrulewidth}
    \textbf{Group} & \textbf{$\alpha$} & \textbf{$K$} & \textbf{C0} & \textbf{C1} & \textbf{C2} & \textbf{C3} & \textbf{C4} & \textbf{C5} \\
    \Xhline{2.5\arrayrulewidth}
    Group 1 & 0, 0.1, 0.2, 0.3, 0.5 & 6 & 39 & 38 & 35 & 30 & 8  & 4 \\
    Group 2 & 0.4                   & 6 & 38 & 37 & 35 & 30 & 10 & 4 \\
    Group 3 & 0.6                   & 6 & 39 & 38 & 36 & 29 & 8  & 4 \\
    Group 4 & 0.7                   & 6 & 39 & 39 & 35 & 31 & 6  & 4 \\
    Group 5 & 0.8                   & 5 & 38 & 35 & 32 & 26 & 23 & - \\
    Group 6 & 0.9                   & 5 & 38 & 35 & 32 & 25 & 24 & - \\
    Group 7 & 1                     & 6 & 47 & 28 & 23 & 20 & 18 & 18 \\
    \Xhline{2.5\arrayrulewidth}
    \end{tabular*}
    \renewcommand{\arraystretch}{1}
    \footnotesize{
    \raggedright
    \\
    \textbf{$\alpha$}: Weighting parameter ($0=$ Distance-based, $1=$ Frequency-based). \textbf{$K$}: Number of detected communities. \\
    \textbf{C0--C5}: Number of nodes assigned to each community (sorted by size). \\
    }
\end{table}

Within each detected community, regional hubs were then identified by applying the PageRank (Equation \ref{eq:pagerank}) and HITS (Equation \ref{eq:hits}) algorithms, capturing passenger flow potential and authoritative transfer structure, respectively. Table \ref{tab:hubs} lists the cities identified as regional hubs for each community (C0 through C5) in every community group, under both algorithms. A comparative view reveals that major metropolitan nodes maintain their status as critical hubs across most scenarios regardless of the algorithm or weighting factor utilized. Gwangju is identified as a hub in all 14 group--algorithm combinations of Table \ref{tab:hubs}, and Seoul in 12 of the 14.

\begin{table}[!htbp]
    \caption{Identified Regional Hubs by Community Group and Algorithm}\label{tab:hubs}
    \begin{adjustbox}{width=\textwidth}
    \begin{tabular}{ccccccccc}
    \Xhline{2.5\arrayrulewidth}
    \textbf{Group} & \textbf{Alg.} & C0\_H & C1\_H & C2\_H & C3\_H & C4\_H & C5\_H \\
    \Xhline{2.5\arrayrulewidth}
    \multirow{2}{*}{1} & P & Gwangju M.C & Seoul S.C & Daegu M.C & Yongin G.G & Boryeong C.N & Muju J.B$^{\dagger}$ \\
                       & H & Gwangju M.C & Seoul S.C & Busan M.C & Yongin G.G & Boryeong C.N & Muju J.B \\ \hline
    \multirow{2}{*}{2} & P & Seoul S.C & Gwangju M.C & Daegu M.C & Yongin G.G & Boryeong C.N & Jinan J.B \\
                       & H & Seoul S.C & Gwangju M.C & Busan M.C & Yongin G.G & Boryeong C.N & Muju J.B \\ \hline
    \multirow{2}{*}{3} & P & Gwangju M.C & Seoul S.C & Daegu M.C & Yongin G.G & Boryeong C.N & Jinan J.B \\
                       & H & Gwangju M.C & Seoul S.C & Busan M.C & Incheon M.C & Boryeong C.N & Muju J.B \\ \hline
    \multirow{2}{*}{4} & P & Gwangju M.C & Daegu M.C & Seoul S.C & Yongin G.G & Boryeong C.N & Jinan J.B \\
                       & H & Gwangju M.C & Daegu M.C & Seoul S.C & Incheon M.C & Boryeong C.N & Muju J.B \\ \hline
    \multirow{2}{*}{5} & P & Daegu M.C & Seoul S.C & Wonju K.W & Jeonju J.B & Gwangju M.C & - \\
                       & H & Daegu M.C & Incheon M.C & Wonju K.W & Jeonju J.B & Gwangju M.C & - \\ \hline
    \multirow{2}{*}{6} & P & Busan M.C & Seoul S.C & Wonju K.W & Jeonju J.B & Gwangju M.C & - \\
                       & H & Daegu M.C & Incheon M.C & Wonju K.W & Jeonju J.B & Gwangju M.C & - \\ \hline
    \multirow{2}{*}{7} & P & Seoul S.C & Chuncheon K.W & Gwangju M.C & Daegu M.C & Jeonju J.B & Busan M.C \\
                       & H & Seoul S.C & Wonju K.W & Gwangju M.C & Daegu M.C & Jeonju J.B & Busan M.C \\
    \Xhline{2.5\arrayrulewidth}
    \end{tabular}
    \end{adjustbox}
    \footnotesize{
    \raggedright
    \\
    \textbf{Group}: Community group defined in Table \ref{tab:community_detection}. \textbf{Alg.}: P (PageRank), H (HITS). $^{\dagger}$Muju J.B for $\alpha \leq 0.1$; Jinan J.B for $0.2 \leq \alpha \leq 0.5$. \\
    Suffixes denote administrative regions: S.C (Special City), M.C (Metropolitan City), G.G (Gyeonggi), K.W (Kangwon), C.B/C.N (Chungbuk/Chungnam), J.B/J.N (Jeonbuk/Jeonnam), G.B/G.N (Gyeongbuk/Gyeongnam). \\
    }
\end{table}

\subsection{RAM Route Development}
Following regional partitioning, the strategy focused on establishing a Hub-and-Spoke RAM overlay. Within each detected community, the node exhibiting the highest centrality was designated as the regional Hub ($V_{hub}$). To address regional disparity, RAM routes were generated to connect these Hubs with vulnerable nodes ($V_{vul}$), defined as those in the lower centrality percentiles (10\% to 50\%). This approach generated 110 experimental scenarios (11 network scenarios $\times$ 2 centrality metrics $\times$ 5 percentile thresholds).

\subsection{Performance Evaluation}
The proposed network enhancements are evaluated systematically across the three dimensions defined in the performance evaluation framework: macro-level structural efficiency, user utility, and topological resilience.

\subsubsection{Macro-Level Structural Efficiency}
The structural analysis evaluates the reduction in network diameter relative to the magnitude of infrastructure expansion. Two optimization objectives are analyzed as the two ends of the cost--performance Pareto frontier: minimizing the total length of added links (cost-efficiency) and maximizing the reduction in network diameter (performance-maximization). Table \ref{tab:pareto_config} summarizes the top three configurations under each objective.

Under the cost-efficiency objective, the introduction of 138 to 150 RAM links (spanning approximately 25,000 to 26,500 km) reduces the network diameter from 5 to 4, with configurations combining high $\alpha$ values (0.8--0.9) and the PageRank algorithm demonstrating the highest cost-efficiency. Added link length serves as an operating-cost proxy rather than a construction cost, as RAM capital costs are concentrated in vertiport conversion. The conversion sites number 51 in the selected configuration (five hubs plus 46 vulnerable nodes). Under the performance-maximization objective, the deployment of over 400 additional RAM links (exceeding 68,000 km) compresses the network diameter from 5 to 3 and the effective diameter from 3 to 2. Achieving this level of connectivity requires substantially larger infrastructure expansion.

\begin{table}[H]
\centering
\caption{Pareto Frontier Configurations: Cost-Efficiency and Performance-Maximization Objectives}
\renewcommand{\arraystretch}{1.1}
\small
\setlength{\tabcolsep}{4pt}
\begin{tabular}{>{\centering\arraybackslash}m{0.16\textwidth}
                >{\centering\arraybackslash}m{0.045\textwidth}
                >{\centering\arraybackslash}m{0.045\textwidth}
                >{\centering\arraybackslash}m{0.055\textwidth}
                >{\centering\arraybackslash}m{0.04\textwidth}
                >{\centering\arraybackslash}m{0.04\textwidth}
                >{\centering\arraybackslash}m{0.04\textwidth}
                >{\centering\arraybackslash}m{0.04\textwidth}
                >{\centering\arraybackslash}m{0.075\textwidth}
                >{\centering\arraybackslash}m{0.075\textwidth}
                >{\centering\arraybackslash}m{0.08\textwidth}
                >{\centering\arraybackslash}m{0.1\textwidth}}
    \Xhline{2.5\arrayrulewidth}
\multirow{2}{*}{\textbf{Objective}} & \multirow{2}{*}{\textbf{$\alpha$}} & \multirow{2}{*}{\textbf{Alg.}} & \multirow{2}{*}{\textbf{Ratio}} & \multicolumn{2}{c}{\textbf{$D$}} & \multicolumn{2}{c}{\textbf{$D_{eff}$}} & \multicolumn{4}{c}{\textbf{Links ($|E|$)}} \\
\cline{5-12}
 &  &  &  & \textbf{(E)} & \textbf{(I)} & \textbf{(E)} & \textbf{(I)} & \textbf{(E)} & \textbf{(I)} & \textbf{Added} & \textbf{Length} \\
    \Xhline{2.5\arrayrulewidth}
\multirow{3}{*}{\makecell{Cost-\\efficiency}}
 & 0.8 & P & 0.1 & 5 & 4 & 3 & 3 & 1716 & 1854 & 138 & 25,251 \\
 & 0.9 & P & 0.1 & 5 & 4 & 3 & 3 & 1716 & 1854 & 138 & 26,193 \\
 & 0.8 & H & 0.1 & 5 & 4 & 3 & 3 & 1716 & 1866 & 150 & 26,473 \\
\hline
\multirow{3}{*}{\makecell{Performance-\\maximization}}
 & 0.8 & P & 0.3 & 5 & 3 & 3 & 2 & 1716 & 2120 & 404 & 68,161 \\
 & 0.9 & H & 0.3 & 5 & 3 & 3 & 2 & 1716 & 2150 & 434 & 77,278 \\
 & 0.7 & H & 0.3 & 5 & 3 & 3 & 2 & 1716 & 2220 & 504 & 89,961 \\
    \Xhline{2.5\arrayrulewidth}
\end{tabular}
\label{tab:pareto_config}
\footnotesize{
\raggedright
\\
\textbf{Alg.}: Hub selection algorithms (P: PageRank, H: HITS). \textbf{Ratio}: Target proportion of vulnerable nodes. \textbf{$D$}: Network Diameter, \textbf{$D_{eff}$}: Effective Diameter (90th percentile). \textbf{(E)}: Existing Network, \textbf{(I)}: Integrated Network. \textbf{Length}: Total length of added RAM links (km). \\
}
\end{table}

\subsubsection{User Utility (Travel Time Analysis)}
To quantify the operational utility of the proposed RAM routes, a shortest-path analysis is conducted across all node pairs. The minimum travel cost between every origin-destination (OD) pair of transfer nodes is computed using the Floyd--Warshall algorithm \citep{floyd1962algorithm}, with geodesic distances between city centroids determined using the Haversine formula. Operational conditions are parameterized with average operating speeds of 100 km/h for conventional intercity and express buses, and 300 km/h for RAM links. To isolate topological efficiency gains derived from structural improvements, externalities such as transfer penalties and waiting times are excluded. The reported reductions therefore represent a topological upper bound on achievable time savings rather than predicted operational travel times.

The baseline average travel time ($T_{avg}$) for the existing network is 113.78 minutes. Table \ref{tab:travel_time} presents the configurations yielding the most significant travel time reductions. RAM integration results in an overall mean $T_{avg}$ of 63.83 minutes across all 110 experimental scenarios, representing a 43\% reduction.

\begin{table}[H]
\centering
\caption{Top Configurations by Average Travel Time ($T_{avg}$)}
\renewcommand{\arraystretch}{1.1}
\small
\begin{tabular}{>{\centering\arraybackslash}m{0.04\textwidth}
                >{\centering\arraybackslash}m{0.08\textwidth}
                >{\centering\arraybackslash}m{0.04\textwidth}
                >{\centering\arraybackslash}m{0.05\textwidth}
                >{\centering\arraybackslash}m{0.03\textwidth}
                >{\centering\arraybackslash}m{0.03\textwidth}
                >{\centering\arraybackslash}m{0.04\textwidth}
                >{\centering\arraybackslash}m{0.04\textwidth}
                >{\centering\arraybackslash}m{0.08\textwidth}
                >{\centering\arraybackslash}m{0.08\textwidth}
                >{\centering\arraybackslash}m{0.08\textwidth}
                >{\centering\arraybackslash}m{0.1\textwidth}}
    \Xhline{2.5\arrayrulewidth}
\multirow{2}{*}{\textbf{Rank}} & \multirow{2}{*}{\textbf{$\alpha$}} & \multirow{2}{*}{\textbf{Alg.}} & \multirow{2}{*}{\textbf{Ratio}} & \multicolumn{2}{c}{\textbf{$D$}} & \multicolumn{2}{c}{\textbf{$D_{eff}$}} & \multicolumn{3}{c}{\textbf{Links ($|E|$)}} & \multicolumn{1}{c}{\textbf{$T_{avg}$}} \\
\cline{5-11}
 &  &  &  & \textbf{(E)} & \textbf{(I)} & \textbf{(E)} & \textbf{(I)} & \textbf{(E)} & \textbf{(I)} & \textbf{Added} \\
    \Xhline{2.5\arrayrulewidth}
1 & 0.1 & P & 0.5 & 5 & 3 & 3 & 2 & 1716 & 2494 & 778 & 52.36 \\
2 & 0.0 & P & 0.5 & 5 & 3 & 3 & 2 & 1716 & 2496 & 780 & 52.43 \\
3 & 0.2--0.6 & P & 0.5 & 5 & 3 & 3 & 2 & 1716 & 2494 & 778 & 52.46 \\
    \Xhline{2.5\arrayrulewidth}
     \multicolumn{4}{c}{\textbf{Overall Mean}} & - & - & - & - & - & - & - & 63.83 \\
         \Xhline{2.5\arrayrulewidth}
 \multicolumn{4}{c}{\textbf{Existing Network}} & 5 & - & 3 & - & 1716 & - & - & 113.78 \\
    \Xhline{2.5\arrayrulewidth}
\end{tabular}
\label{tab:travel_time}
\footnotesize{
\raggedright
\\
\textbf{Alg.}: Hub selection algorithms (P: PageRank, H: HITS). \textbf{Ratio}: Target proportion of vulnerable nodes. \textbf{$D$}: Network Diameter. \textbf{$D_{eff}$}: Effective Diameter (90th percentile). \textbf{(E)}: Existing Network, \textbf{(I)}: Integrated Network. \textbf{$T_{avg}$}: Average Travel Time of all pairs (minutes). \textbf{Overall Mean}: Mean of $T_{avg}$ across all 110 cases. \textbf{Added}: Number of additional RAM links. \\
}
\end{table}

Under the best-performing configuration for $T_{avg}$ ($\alpha=0.1$, PageRank, Ratio=0.5), $T_{avg}$ decreases to 52.36 minutes, a maximum reduction of 54\%. Among the ten best-performing configurations, the PageRank algorithm is utilized in nine instances. This suggests that PageRank, by accounting for global traversal probabilities, identifies hub locations more effective at minimizing network-wide travel time compared to the authority-based ranking of HITS.

\subsubsection{Topological Resilience}
Resilience is assessed using the structural robustness metric ($R$) under targeted node attacks. Table \ref{tab:ANC_summary} presents the scenarios exhibiting the highest resilience. In all of the top-ranked cases, the weighting parameter $\alpha$ is 1.0, indicating that frequency-oriented network definitions yield the most robust augmented topologies. The highest-performing configuration ($\alpha=1.0$, PageRank, Ratio=0.5) increases the average $R$ from 0.375 to 0.422. The degradation profile of the largest connected component under attack for the selected network specification is illustrated in Figure \ref{fig:optimal_process}c.

\begin{table}[H]
    \centering
    \caption{Robustness Evaluation: Top Configurations by Average $R$}
    \renewcommand{\arraystretch}{1.2}
    \small
    \begin{tabular}{>{\centering\arraybackslash}m{0.065\textwidth}
                    >{\centering\arraybackslash}m{0.065\textwidth}
                    >{\centering\arraybackslash}m{0.065\textwidth}
                    >{\centering\arraybackslash}m{0.065\textwidth}
                    >{\centering\arraybackslash}m{0.1\textwidth}
                    >{\centering\arraybackslash}m{0.1\textwidth}
                    >{\centering\arraybackslash}m{0.1\textwidth}
                    >{\centering\arraybackslash}m{0.1\textwidth}
                    >{\centering\arraybackslash}m{0.1\textwidth}}
        \Xhline{2.5\arrayrulewidth}
    \multirow{2}{*}{\textbf{Rank}} & \multirow{2}{*}{\textbf{$\alpha$}} & \multirow{2}{*}{\textbf{Alg.}} & \multirow{2}{*}{\textbf{Ratio}} & \multirow{2}{*}{\textbf{Added}} &\multicolumn{4}{c}{\textbf{Average $R$}} \\
    \cline{6-9}
     &  &  & & & \textbf{$C_B$} & \textbf{$C_C$} & \textbf{$C_D$} & \textbf{Avg.} \\
    \Xhline{2.5\arrayrulewidth}
    1 & 1.0 & P & 0.5 & 782 & 0.4566 & 0.4892 & 0.3191 & 0.4216 \\
    2 & 1.0 & P & 0.4 & 628 & 0.4616 & 0.4890 & 0.3067 & 0.4191 \\
    3 & 1.0 & P & 0.2 & 322 & 0.4541 & 0.4890 & 0.3032 & 0.4154 \\
    \Xhline{2.5\arrayrulewidth}
     \multicolumn{5}{c}{\textbf{Measurement Mean}} & 0.4197 & 0.4768 & 0.2951 & 0.3972 \\
    \Xhline{2.5\arrayrulewidth}
    \multicolumn{5}{c}{\textbf{Existing Network (Baseline)}} & 0.3816 & 0.4613 & 0.2831 & 0.3754 \\
    \Xhline{2.5\arrayrulewidth}
\end{tabular}
\label{tab:ANC_summary}
\footnotesize{
\raggedright
\\
\textbf{Alg.}: Hub selection algorithms (P: PageRank, H: HITS). \textbf{Ratio}: Target proportion of vulnerable nodes. \textbf{Added}: Number of additional RAM links. \textbf{Avg.}: Mean value of the three centrality-based $R$ scores. \textbf{$C_B, C_C, C_D$}: Robustness metrics based on Betweenness, Closeness, and Total Degree Centrality. \\
}
\end{table}

\subsection{Optimal Network Specification}
While the preceding evaluation covered 110 scenarios, this section details a specific network configuration selected to balance topological efficiency and infrastructure constraints based on the proposed framework. For the South Korean case study, a hierarchical selection criterion is applied to prioritize structural connectivity. The primary objective is the minimization of the effective diameter ($D_{eff}$). The secondary objective is the minimization of the total length of added RAM links, utilizing total spatial distance as a proxy for infrastructure scaling requirements.

The configuration satisfying these hierarchical criteria utilizes the PageRank algorithm with $\alpha=0.8$ and a target ratio of 0.3. This topology achieves the primary objective by reducing the effective diameter to 2 (interpolated value 2.05, with 89.5\% of ordered pairs within two hops). Among the configurations reaching this $D_{eff}$ value (Table \ref{tab:pareto_config}), it requires the minimum infrastructure expansion of 404 added links, thereby fulfilling the secondary objective. The selection rule is lexicographic, minimizing $D_{eff}$ first and total added length second.

\begin{figure}[!t]
\makeatletter\def\@captype{table}\makeatother
\centering
\caption{Optimal RAM-Integrated Network ($\alpha=0.8$, PageRank, Ratio 0.3)}
\label{tab:optimal_spec}
\renewcommand{\arraystretch}{1.2}
\small
\begin{tabular}{
    >{\centering\arraybackslash}m{0.05\textwidth}
    >{\centering\arraybackslash}m{0.1\textwidth}
    >{\centering\arraybackslash}m{0.08\textwidth}
    >{\centering\arraybackslash}m{0.08\textwidth}
    >{\centering\arraybackslash}m{0.1\textwidth}
    >{\centering\arraybackslash}m{0.08\textwidth}
    >{\centering\arraybackslash}m{0.08\textwidth}
    >{\centering\arraybackslash}m{0.08\textwidth}
    >{\centering\arraybackslash}m{0.08\textwidth}
    }
    \Xhline{2.5\arrayrulewidth}
    \multirow{2}{*}{\textbf{$D$}} & \multirow{2}{*}{\textbf{$D_{eff}$}} & \multicolumn{3}{c}{\textbf{Links ($|E|$)}} & \multicolumn{4}{c}{\textbf{Average $R$}} \\
    \cline{3-9}
     & & \textbf{Total} & \textbf{Added} & \textbf{Length} & \textbf{$C_B$} & \textbf{$C_C$} & \textbf{$C_D$} & \textbf{Avg.} \\
    \Xhline{1.5\arrayrulewidth}
    3 & 2 & 2120 & 404 & 68,161 & 0.413 & 0.470 & 0.299 & 0.394 \\
    \Xhline{2.5\arrayrulewidth}
    \multicolumn{2}{c}{\textbf{Hubs}} & \multicolumn{7}{l}{Daegu M.C, Seoul S.C, Wonju K.W, Jeonju J.B, Gwangju M.C} \\ \hline
    \multicolumn{2}{c}{\multirow{6}{*}{\parbox{2.5cm}{\centering \textbf{Targeted Vulnerable Nodes (46)}}}} & \multicolumn{7}{p{0.75\textwidth}}{\footnotesize Ansan G.G, Hwacheon K.W, Goesan C.B, Gurye J.N, Yeongyang G.B, Hanam G.G, Seongju G.B, Buan J.B, Bonghwa G.B, Yangju G.G, Muju J.B, Yanggu K.W, Damyang J.N, Uiseong G.B, Cheorwon K.W, Yeosu J.N, Paju G.G, Danyang C.B, Jangsu J.B, Boeun C.B, Cheongdo G.B, Siheung G.G, Haman G.N, Goheung J.N, Jindo J.N, Imsil J.B, Okcheon C.B, Gimpo G.G, Uiryeong G.N, Sinan J.N, Jangseong J.N, Hongseong C.N, Gimcheon G.B, Wando J.N, Seocheon C.N, Yangpyeong G.G, Gwacheon G.G, Gyeryong C.N, Gwangmyeong G.G, Yeongwol K.W, Goseong K.W, Gunpo G.G, Yeongdong C.B, Taean C.N, Namhae G.N, Guri G.G} \\
    \Xhline{2.5\arrayrulewidth}
\end{tabular}
\footnotesize{
\raggedright
\\
\textbf{$D$}: Network Diameter, \textbf{$D_{eff}$}: Effective Diameter (90th percentile). \textbf{Added}: Number of additional RAM links. \textbf{Length}: Total length of added RAM links (km). \textbf{Avg.}: Mean value of the three centrality-based $R$ scores. \textbf{$C_B, C_C, C_D$}: Robustness metrics based on Betweenness, Closeness, and Total Degree Centrality. \\
}

\vspace{10pt}
\makeatletter\def\@captype{figure}\makeatother
\centering
\includegraphics[width=\textwidth]{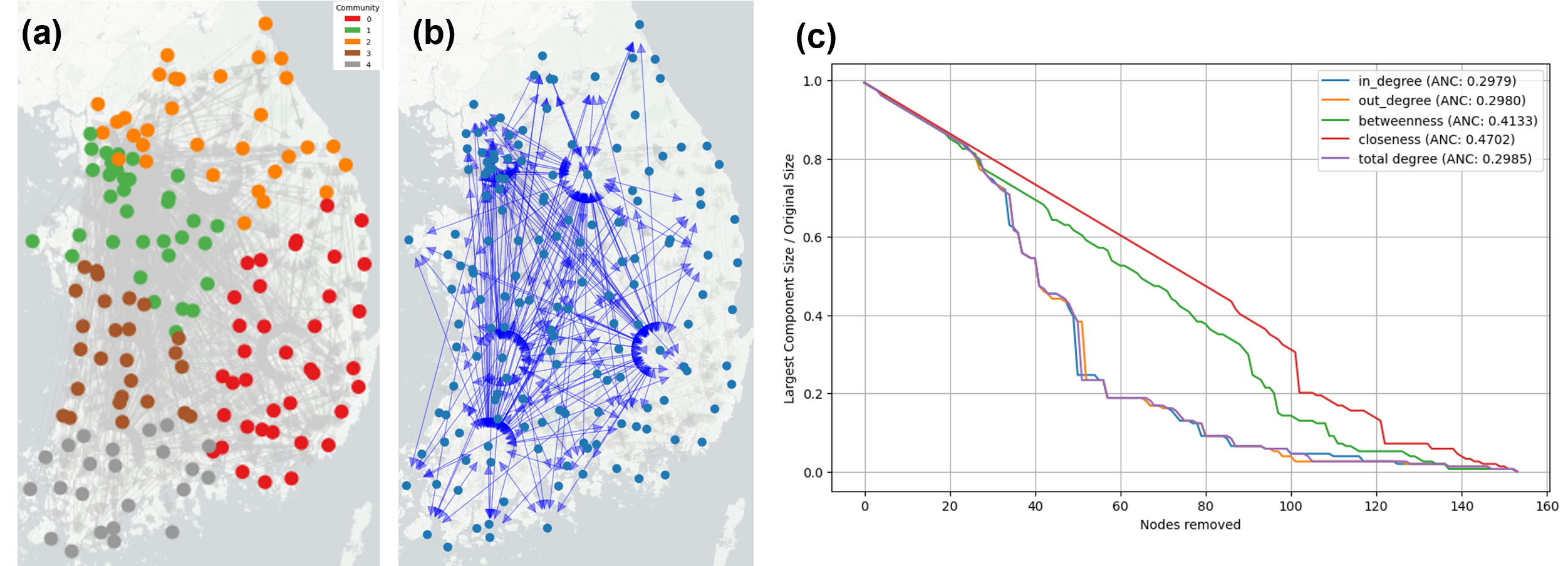}
\caption{Implementation process of the optimal topology: (a) results of consensus community detection, (b) the proposed network architecture connecting regional hubs and vulnerable nodes, and (c) robustness profile against targeted attacks.}
\label{fig:optimal_process}
\end{figure}

As detailed in Table \ref{tab:optimal_spec} and Figure \ref{fig:optimal_process}, this configuration identifies five regional hubs ($V_{hub}$): Daegu, Seoul, Wonju, Jeonju, and Gwangju. The network architecture establishes direct RAM connections between these hubs and 46 vulnerable nodes ($V_{vul}$). Furthermore, the robustness analysis yields an average structural robustness ($R$) of 0.394 against targeted node disruptions. The configuration reduces $T_{avg}$ to 61.0 minutes, which is 46\% below the 113.78-minute baseline.

The operational profile of the 404 added links warrants qualification. Their mean great-circle stage length is 169 km, with a maximum of 397 km, and 67\% fall inside the 100--300 km RAM envelope. A total of 28 links exceed 300 km and would require hybrid-electric equipment or intermediate routing, while 104 links fall below 100 km, where ground DRT dominates. Excluding the 28 links beyond the envelope leaves the results essentially unchanged ($T_{avg}=61.0$ minutes). Because 300 km/h is cruise rather than block speed, a 200 km/h assumption lowers the reduction from 46\% to 33\%, and adding a request-dispatch wait of 20 or 40 minutes per aerial boarding lowers it further to 27\% and 15\%, respectively.

Furthermore, several designated vulnerable nodes (e.g., Gwacheon, Gwangmyeong, Guri) are Seoul-metropolitan satellites whose low intercity-bus centrality reflects metropolitan-rail substitution rather than isolation. A capital-region screen, following the screening step noted in the methodology, removes these 11 Gyeonggi satellites and leaves 35 vulnerable nodes with 306 aerial links. The screened configuration attains $T_{avg}=64.5$ minutes, a 43\% reduction, so the reported gains do not depend on the unscreened nodes.

\section{Discussion}

\subsection{Trade-offs in Network Efficiency and Infrastructure Investment}
The comparative evaluation of the generated scenarios underscores a fundamental principle of diminishing marginal returns in RAM network expansion. Initial investments comprising approximately 138 to 150 RAM links achieve a moderate but critical reduction in the network diameter from 5 to 4. However, achieving the minimum effective diameter observed across the scenario space ($D_{eff}=2$) requires a disproportionately larger capital expenditure, necessitating over 400 additional links and exceeding 68,000 km in spatial coverage. This trade-off indicates that an aggressively meshed architecture may be financially prohibitive despite being mathematically optimal.

Furthermore, the structural analysis provides critical insights into hub identification strategies for emerging mobility networks. The consistent superiority of the PageRank algorithm over HITS in minimizing average travel time ($T_{avg}$) reveals the operational dynamics of transit-integrated networks: in a Hub-and-Spoke RAM system, identifying hubs based on global flow dynamics proves significantly more effective at bridging structural bottlenecks than relying solely on localized structural authority.

Consequently, the specific configuration highlighted above ($\alpha=0.8$, PageRank, Ratio 0.3) represents a distinct operational strategy rather than merely a numerical optimum. By favoring a high $\alpha$ value, the model anchors the RAM overlay onto nodes with pre-existing high-frequency services, so that the newly integrated high-speed links act as high-capacity corridors bridging the most active yet topologically separated regional clusters. This configuration improves structural robustness over the baseline ($R=0.394$ vs.\ 0.375), although frequency-pure ($\alpha=1.0$) network definitions achieve the highest $R$, exposing a robustness--efficiency trade-off. The result confirms that an optimal RAM network should harmonize with the behavioral flow of the existing surface transit rather than merely overwriting its spatial gaps.

The hub-and-spoke concentration also creates a new exposure. Each hub carries 13--22\% of the 404 aerial links, and the augmented topology is accordingly least robust under degree-based targeted attacks ($R=0.299$ versus 0.470 under closeness-based attacks in Figure \ref{fig:optimal_process}c). Weather closure of one or two hub vertiports would suspend a substantial share of the overlay, and designating a secondary hub within each community is a natural mitigation left for future work.

\subsection{Feasibility of Retrofitting}
The proposed network augmentation relies fundamentally on the retrofitting of existing infrastructure rather than greenfield construction. The critical nodes identified for RAM integration largely correspond to existing legacy terminals, which face declining utilization and offer significant potential for repurposing.

The feasibility of this retrofitting approach is supported by the physical characteristics of these terminals. Bus terminals typically possess large land availability, established passenger waiting areas, and maintenance infrastructure including electrical systems, which can be adapted for RAM energy requirements. This economic logic directly addresses the primary cost barrier to RAM deployment. This logic is not specific to South Korea. In the United States, where downtown intercity bus depots have been progressively divested \citep{schwieterman2024back}, the same brownfield strategy offers a transferable, lower-cost pathway to regional aerial mobility infrastructure. The transferability of the framework rests on three minimal conditions rather than on any Korea-specific circumstance: the availability of schedule data in the globally standardized GTFS format, decommissioned or underutilized terminal assets whose footprints and utility connections remain intact, and a regional mobility gap in the 100--300 km envelope that neither ground transit nor commercial aviation serves economically. Any region satisfying these three conditions can replicate the analysis directly.

From a network perspective, the study confirms that connecting these specific regional hubs ($V_{hub}$) with vulnerable nodes ($V_{vul}$) via RAM links reduces topological travel time (by up to 54\% across scenarios and 46\% in the selected configuration) and delays network fragmentation under targeted attacks (average $R$ rising from 0.375 to 0.394).

\subsection{Constraints and Policy Implications}
While the topological and operational benefits of the RAM-integrated network are evident, realizing this system requires addressing significant multidimensional constraints.

First, airspace regulations present a primary barrier. The overlap of densely populated regions with military operational areas in South Korea complicates flight path planning, and current airspace configurations are not optimized for RAM operations. Policy frameworks must evolve to introduce flexible airspace management and dedicated control agencies. Weather further bounds availability, as eVTOL operations are sensitive to icing, gusts, and visibility minima, and the aerial layer's resilience contribution is therefore conditional. Community acceptance, particularly regarding noise exposure around converted terminals in built-up areas, will likewise condition deployment.

Second, economic viability remains a challenge due to high capital and operational expenditures. While legacy grid connections lower entry costs, they do not eliminate the need for charging-infrastructure upgrades sized to eVTOL peak loads \citep{cox2023impacts}. To mitigate these costs, the network operation must move away from fixed-schedule models. The implementation of DRT systems is essential to align flight schedules with real-time demand, thereby maximizing fleet utilization and ensuring that high-cost RAM assets are not deployed inefficiently. A small demand-responsive fleet based at a few hub vertiports can serve many thin spokes that would each otherwise require a standing subsidized bus route. Quantifying this per-passenger subsidy trade-off against the bus baseline remains a necessary precondition for deployment. Ground-based DRT vehicles remain the lower-cost instrument for short, road-competitive links, while the RAM overlay is reserved for corridors in the 100--300 km envelope where terrain and indirect road networks make surface travel times structurally uncompetitive. Operated in this public DRT form, RAM remains a demand-responsive extension of the public transit system rather than a premium service.

Finally, integration constraints must be overcome to ensure seamless multimodal connectivity. The theoretical travel time reductions calculated in this study assume efficient transfers; in practice, inconsistent schedules and physical transfer barriers can negate these gains. Successful implementation mandates the development of real-time data sharing systems between RAM operators and existing ground transit agencies to synchronize schedules, along with policy support to upgrade the physical interfaces at bus terminals. In particular, pad throughput and charging capacity at converted terminals will bound achievable service frequencies, favoring a phased deployment that begins with the highest-ranked hubs. Enabling instruments already exist: FAA vertiport design guidance (Engineering Brief No.~105), EASA vertiport specifications (PTS-VPT-DSN), and the US Essential Air Service program's subsidy precedent for thin-market public air connectivity.

\section{Conclusion}

This study addresses the dual challenge of deteriorating ground transportation infrastructure and regional connectivity severance by proposing a symbiotic integration of RAM with the existing intercity bus network, establishing a weighted graph-theoretic methodology on GTFS data to identify structural vulnerabilities and strategically deploy RAM links to fortify the aging transit backbone.

The introduction of RAM links, specifically connecting identified regional hubs ($V_{hub}$) to structurally vulnerable nodes ($V_{vul}$), resulted in a topological compression of the network, reducing the effective diameter from 3 to 2 in the selected configuration and, across the scenario space, decreasing average travel times by up to 54\% in topological terms. Beyond efficiency, the analysis confirms a significant enhancement in network resilience: the augmented topology exhibits delayed fragmentation under targeted centrality-based attacks, with RAM links serving as critical redundancies during service disruptions or infrastructure failures.

From a strategic perspective, this research establishes the topological case for infrastructure recycling. Repurposing these underutilized facilities as vertiports not only mitigates the prohibitive land acquisition costs associated with greenfield projects but also revitalizes the connectivity of underserved rural communities, thereby addressing issues of regional extinction and spatial equity.

However, several limitations warrant further investigation to transition this framework from theoretical topology to operational reality. The current network construction relies on service frequency as a proxy for demand, no operational-envelope screen was applied during link generation, and the graph-based routing does not account for three-dimensional airspace constraints such as no-fly zones, terrain obstacles, or terminal airspace capacity. The March 2022 snapshot also falls within the pandemic period of suppressed frequencies. Network contraction is precisely the condition the framework targets, but hub and community identification should be cross-validated against post-pandemic feeds. Benchmarking the link selection against random and greedy link-addition baselines under a matched vertiport budget also remains open. Future research should therefore incorporate origin-destination (OD) passenger data and demographic factors to validate economic viability, integrate continuous spatial data with discrete network models to develop realistic 3D flight corridors, extend the resilience assessment toward percolation-based cascading-failure analysis \citep{ma2025assessing}, and explore dynamic demand-responsive scheduling algorithms that synchronize RAM flight manifests with ground transit timetables in real time. Replicating the framework on other national networks with published GTFS feeds would further establish its generality.

In conclusion, this study provides a foundational blueprint for the convergence of legacy ground transport and emerging aerial mobility. It suggests that the most effective path forward for RAM is not to replace existing systems, but to evolve them into a resilient, multimodal network that restores essential regional access for the communities that lost it.

\section*{AUTHOR CONTRIBUTIONS}
The authors confirm contribution to the paper as follows: study conception and design: D.~Yoon, S.~Kim, Y.~Yoon; data collection: D.~Yoon, S.~Kim; analysis and interpretation of results: D.~Yoon, S.~Kim, Y.~Yoon; draft manuscript preparation: D.~Yoon. All authors reviewed the results and approved the final version of the manuscript.

\section*{DECLARATION OF CONFLICTING INTERESTS}
The authors declared no potential conflicts of interest with respect to the research, authorship, and/or publication of this article.

\section*{FUNDING}
The authors disclosed receipt of the following financial support for the research, authorship, and/or publication of this article: This work was supported by the National Research Foundation of Korea (NRF) grant funded by the Korea government (MSIT) (No.~RS-2025-00517342), and by the Center for Advanced Urban Systems (CAUS) of the Korea Advanced Institute of Science and Technology (KAIST) funded by GS~E\&C.

\section*{DECLARATION OF GENERATIVE AI AND AI-ASSISTED TECHNOLOGIES}
During the preparation of this manuscript, the authors used AI-assisted tools to check the grammar. The authors reviewed and edited the content as needed and take full responsibility for the content of the publication.

\bibliographystyle{trb}
\bibliography{references}
\end{document}